\documentclass[a4paper,11pt]{article}
\usepackage{jinstpub} 
\usepackage{siunitx}
\usepackage{lineno}

\title{\boldmath Study for a combined Second and Third Harmonic
	dispersion interferometry for plasma density measurement}

\author[a, 1]{F. Filippi\note{Corresponding author.}}

\author[a]{D. Fiorucci}
\author[a]{A. Fassina}
\author[a]{M. A. Caponero}
\author[a]{G. Rocchi}
\author[a]{O. Tudisco}
\author[a, b]{F. Alladio}
\author[a]{and P. Micozzi}

\affiliation[a]{ENEA Centro Ricerche Frascati, Frascati, Italy}
\affiliation[b]{INAF – IAPS, Via Fosso del Cavaliere 100, 0133 Rome, Italy}

\emailAdd{francesco.filippi@enea.it}

\abstract{Several fusion devices have been implemented high harmonic dispersion interferometer, which has been used to measure the line-integrated electron density (LIED). This diagnostic technique is based on a laser beam which propagates through the plasma collinearly with the beam converted into one of its harmonics, typically the second-harmonic. Being the plasma a dispersive medium, the beams are subject to different phase shifts from which it is possible to retrieve the plasma free electron density. 

In this study, we propose the simultaneous use of more up-converted beams to collinearly probe the plasma at the same time. A third-harmonic beam may propagate collinearly to the fundamental and second-harmonic converted laser, with a small increase in the complexity of the setup. The use of more harmonics makes this device more robust to fringe skips and increases the robustness of the measurement. However, the low conversion efficiency of nonlinear crystals for higher-order harmonic generation remains one of the primary challenges to be addressed. The main advantages and issues of this proposed setup will be discussed. Estimations of the raw and processed signals in a typical fusion device scenario with a NdYAG laser will be presented, together with a schematic of a possible implementation of this diagnostic.  

The schematic presented here can be easily adapted to other laser wavelengths and other applications where high integrated refractive index variation is expected. 
}


\begin{document}
\maketitle
\flushbottom

\section{Principles of Dispersion Interferometry}
\label{sec:intro}

High Harmonics Dispersion Interferometer, or simply, Dispersion Interferometer (DI) is a common-path interferometer based on the generation of higher harmonics which crosses the plasma collinearly with the beam at its fundamental. For most of the fusion plasmas, the anisotropy caused by the magnetic field can be neglected for lasers in the near-visible range, so the plasma refractive index can be written as:
\begin{equation}
	\label{eq::refrindex}
	N_{\lambda} \left( z \right) = \sqrt{1 - \frac{n_e}{ n_c \left( \lambda \right) }}
\end{equation}
where $\lambda$ is the wavelength of a generic laser crossing the plasma,  $n_e$ is the plasma free electron density and $n_c \left( \lambda \right) = \left( 2 \pi \right)^2 \frac{m_e \epsilon_0 c^2}{e^2}\frac{1}{\lambda^2}$ is the plasma critical density, i.e. the density above which the electro-magnetic radiation of wavelength $\lambda$ cannot propagate through the plasma. It is easy to demonstrate that for a generic q-th harmonic of the laser wavelength $\lambda$, i.e. $\lambda_q = \lambda/q$, being $q$ an integer number, the critical density for the higher harmonic is related to the critical density of its fundamental through the relation $n_c \left( \lambda_q \right) = q^2 n_c \left( \lambda \right) $.

Two laser beams having different wavelength and crossing the plasma collinearly experience different phase shifts whose difference is expressed by the following formula 
\begin{equation}
	\label{eq::Dphi}
	\Delta \phi_{q} =  \frac{2 \pi q}{\lambda} \int_{L} N_{\lambda}\left( z \right) - N_{\lambda / q} \left( z \right) dz  
\end{equation}
or, in a more practical way
\begin{equation}
	\label{eq::DphiRad}
	\Delta \phi_{q} \left[\mathrm{rad}\right] \simeq - 2.8 \times 10^{-15} \ \frac{q^2-1}{q} \ \lambda \ \int_L n_e dz
\end{equation}
By measuring this difference, it is possible to retrieve the line integrated plasma density (LIED) $\int_L n_e dz$ along the laser propagation path into the plasma.

The most common application of dispersion interferometry is the second-harmonic interferometry (SHI) \cite{Hopf1980}, widely used in many applications \cite{Velsko1986} and in particular in fusion machines, where heterodyne \cite{Akiyama2018, Bagryansky2006} and homodyne \cite{Brandi2020} DI schemes have been implemented and possible future implementations are currently under study for ITER \cite{Akiyama2016} and DTT \cite{Filippi2022}. This technique is particularly appreciated because of its simple alignment procedure, stability and relative insensitivity to vibration. A less common implementation uses the third-harmonic (THI) \cite{Brandi2008}, which gain advantages from the higher dispersion difference between the third-harmonic and the fundamental, reaching higher sensitivity at the expense of a lower signal-to-noise ratio, caused by the lower conversion efficiency of a third-order harmonic generator.

In this article, we present an homodyne configuration of a combined SHI and THI (cSTHI), where the second- and third-harmonic of a Nd:YAG laser are simultaneously used to measure the free electron plasma density of a nuclear fusion device. The use of two collinear DIs allow to mitigate the problem of the fringe skips, since the comparison of the two measurements allow to reconstruct without ambiguity the trend of the LIED along all the plasma discharge, even in scenarios where large plasma density excursion is expected and there is a long propagation path through the plasma. This features ensure the possibility to use cSTHI for LIED measurement and real-time feedback in large fusion devices. 

The device has been studied for the Proto-SPHERA (Prototype of a Spherical Plasma for Helicity Relaxation Assessment) experiment \cite{Alladio2024}, where the confined plasma geometry is simply connected: no metal conductor is topologically linked to the plasma torus. A SHI is already implemented and it is routinely used to measure the LIED along the diameter of the machine. The future upgrade of this experiment will envisage higher plasma densities at the flat top, with the risk of producing ambiguity in the interferometer signal, then an upgrade of the existing SHI is required.

The schematic presented here can be easily adapted to other laser wavelengths and other applications where high integrated refractive index variation is expected. 
 
\section{Combining SHI and THI}
\begin{figure}[htbp]
	\centering
	\includegraphics[width=.9\textwidth]{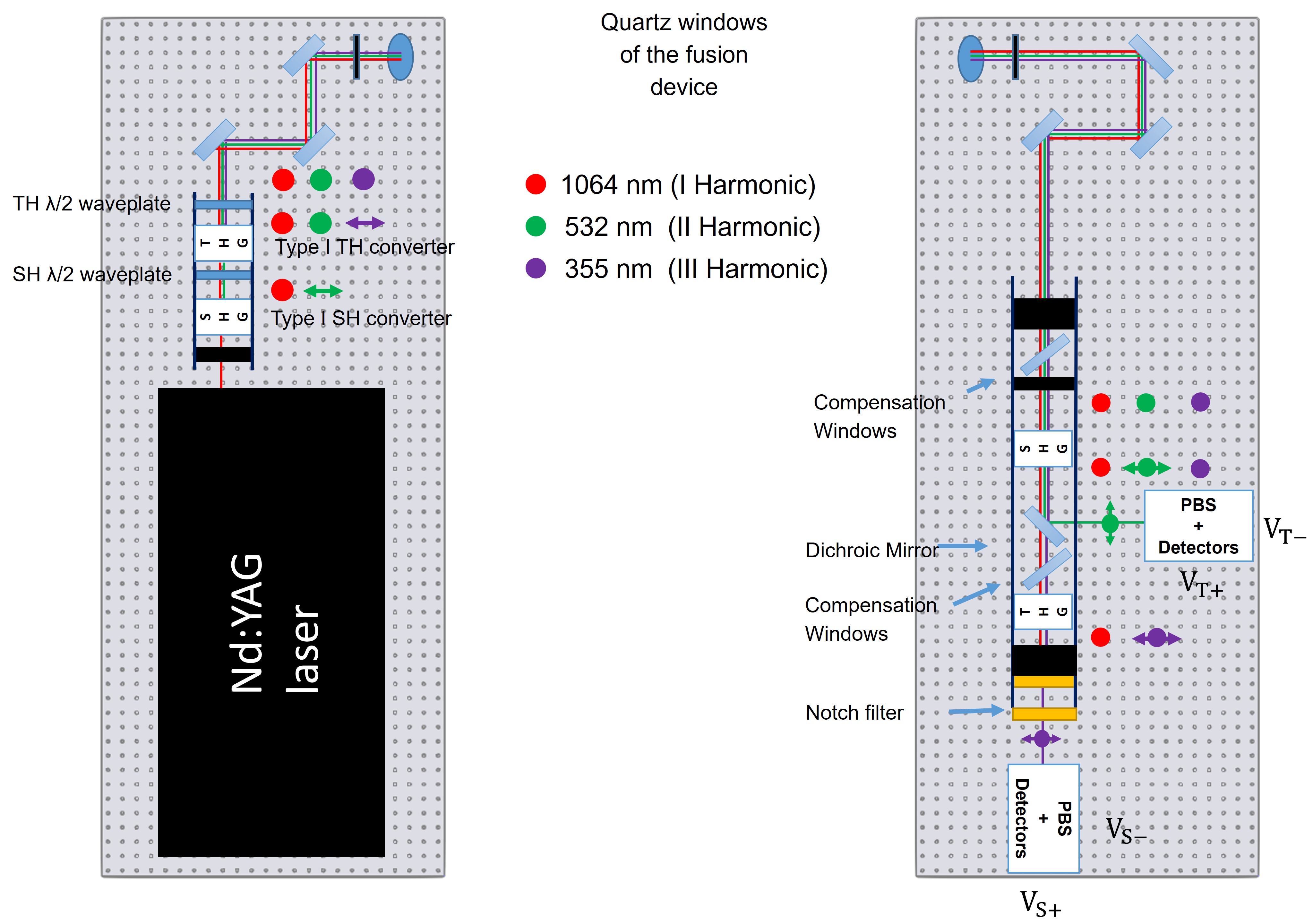}
	\caption{cSTHI launcher and catcher schematics. Collimating optics and plasma chamber are not represented. The laser is linearly polarized and its polarization is schematically represented with a dot for the vertical polarization ($\cdot$) and an arrow for horizontal polarization ($\leftrightarrow$) (with respect to the plane of the optical table). Conversion crystals are Type I harmonic generators (respectively, SHG for the second harmonic and THG for the third). Eventually, two Polarizing Beam Splitters (PBS) rotated at \SI{45}{\degree} respect to the polarization of the beams allow to produce interference. Four photodiodes detectors, two per each channel, let the acquisition of the signals. \label{fig::Schematic}}
\end{figure}

In this article we analyze a possible implementation of the cSTHI with a continuous wave Nd:YAG laser, with fundamental wavelength $\lambda =$ \SI{1064}{\nano\meter} and linear polarization. The schematic of the proposed interferometer is represented in Fig. \ref{fig::Schematic}. 
The operating principle of the combined SHI and THI can be summarized as follows: (i) the laser is converted to the higher harmonics by a second-harmonic generator (SHG) and a third-harmonic generator (THG) in the launching stage. This implementation uses Type I converting crystals, meaning the higher harmonic is generated with a linear polarization perpendicular to that of the fundamental. Two waveplates provide that all the laser beams, the fundamental and the second- and third-harmonics, exit with the same polarization orientation. (ii) The fundamental and high harmonic beams propagate collinearly through the plasma. Being the plasma a dispersive medium, the three beams are subject to different phase shifts as highlighted by eq. \eqref{eq::refrindex}. (iii) The beams are then collected by the proper optics (not shown in the figure) in the catcher stage. Any optical element traversed by the beams introduces a spurious phase shift due to chromatic dispersion. This contribution can be effectively compensated by tilting a remotely controlled window, named compensation window. The first compensation window may be used to compensate the spurious phase between the fundamental- and second-harmonic beams. The tilted window induces a small transversal displacement between the two beams which does not affect the measurement for small angles. (iv) A second Type I SHG converts again part of the fundamental beam, generating an another second harmonic beam with linear polarization othogonal to the previous one. The signals are then separated by a dichroic mirror. The two orthogonally polarized second-harmonic beams are mixed by using Polarizing Beam Splitters (PBS) rotated at \SI{45}{\degree} respect to the polarization of the beams producing interference. The interfering beams are detected by using photomultipliers in combination with multi-mode optical fibers. The signal can then be recorded. (v) A second compensation window can be used to compensate the spurious phase between the first and the third-harmonic. Then a Type I THG converts again part of the fundamental. A set of filters and dichroic mirrors filters the fundamental beam, so the THI signal can be recorded as described in previous point.

In both the SHI and THI, the signals from the two photodiodes connected to the PBS, defined as $V_{\pm}$, can be summed in order to reject the small fluctuation of the laser intensity
\begin{equation}
\label{eq::R}
R = \frac{V_+ - V_-}{V_+ + V_-} \simeq \alpha + V \cos \left(\Delta \phi + \phi_0\right)
\end{equation}
where the responsivity $\alpha = \left(\alpha_+ - \alpha_- \right) /  \left(\alpha_+ + \alpha_- \right)$ is related to the single detector responsivities, and the visibility $V = 2 \sqrt{\beta_1 \beta_2}/\left(\beta_1 + \beta_2\right)$ is given by the efficiency of the harmonic generators. The phase $\phi_0$ is the spurious phase given by the optical elements whose value may be opportunely compensated by the compensation windows. $\Delta \phi$ is the phase shift caused by the plasma dispersion. By inverting eq. \ref{eq::R}, it is possible to retrieve the LIED. 

For a single DI, the maximum phase shift measurable without ambiguity is $ \left| \Delta \phi  \right| = \pi /2 $. Above this value, it is not possible with a single DI signal to distinguish an increasing LIED from a decreasing one. Instead, combining the SHI with the THI it is possible to follow without ambiguity the trend of the LIED, potentially with no limitations. In fact, in the approximation given by eq. \ref{eq::refrindex}, the two signals $\Delta\phi_{2}$ and $\Delta \phi_{3}$ cannot be at the same time in a minimum/maximum point, as can be seen solving a system of eq. \ref{eq::DphiRad} for the SHI and THI. When one of the two DI reaches a peak or a trough, it is possible to follow the trend of the LIED observing the first derivative of the other DI. This suggests that the combined SHI and THI can be safely used for a feedback in the large fusion machines. Nevertheless, in a real acquisition it must be taken into account the quantization of the acquiring system, the noise and more in general the non-idealities which affect the sensitivity of the system. In this case, to avoid ambiguities, the peaks and troughs should be sufficiently separated to be clearly distinguished during the analysis. A proper adjustment of the initial phase for one of the two channels (which can be achieved by tilting the compensating windows) can move the possible confusing points away from the operational domain of the machine.


\section{Synthetic signal and analysis}
To test the functioning principle of this device, we calculated a synthetic signal which dramatically overcomes the maximum plasma electron density envisaged in the Phase II of Proto-SPHERA, to test the robustness of the system for the most challenging scenarios. We set a maximum line integrated electron density of 
\SI{1.2E21}{\per \meter \squared}. The rise time of the density is set to \SI{100}{\milli \second}, as expected in Proto-SPHERA. 

\begin{figure}[htbp]
	\centering
	\includegraphics[width=.84\textwidth]{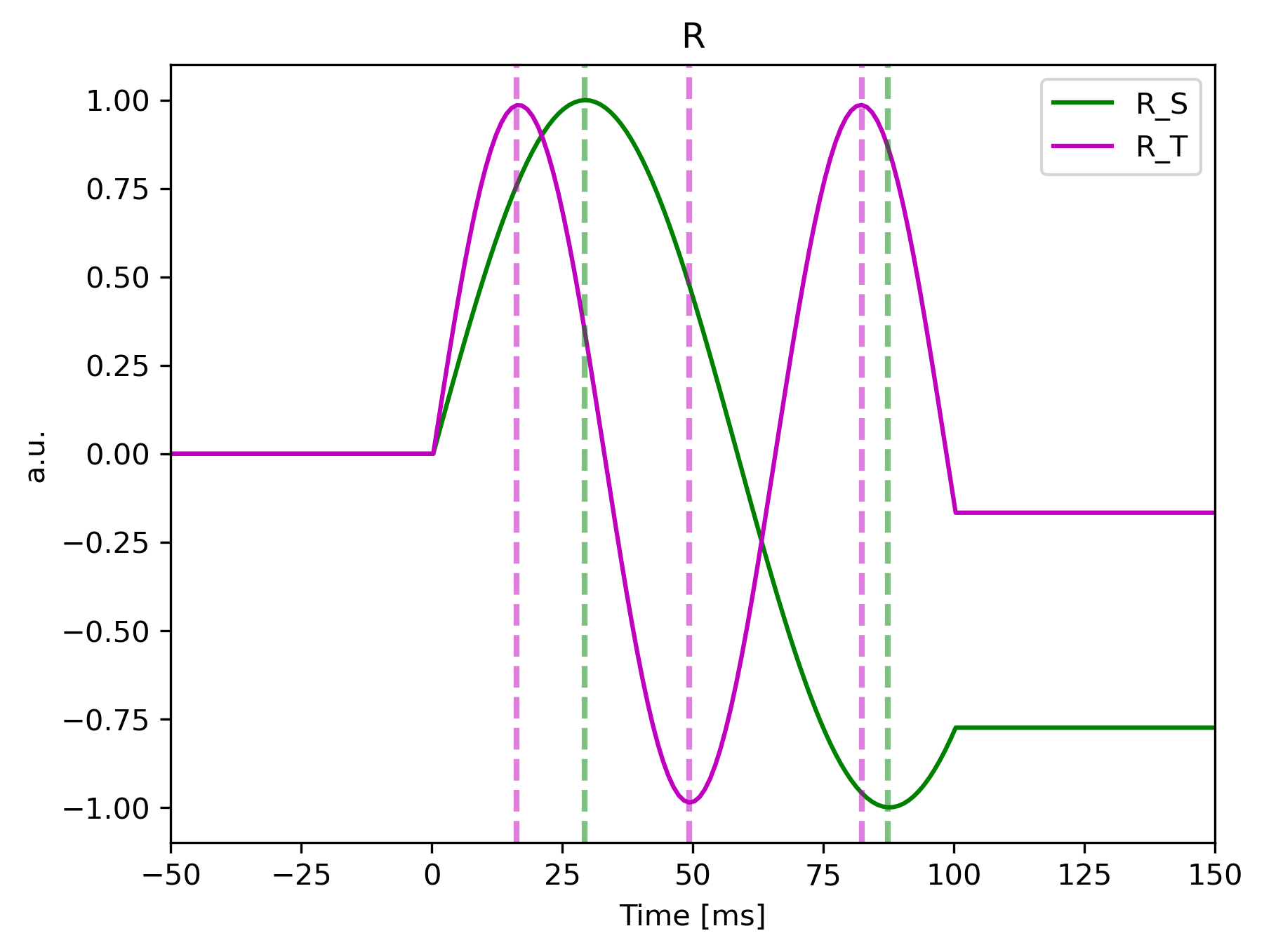}
	\caption{Raw synthetic signals for the SHI (R\_S) and the THI (R\_T) for a plasma density ramp of maximum LIED of \SI{1.2E21}{\per \meter \squared}. The peaks and the troughs of the two functions are highlighted by vertical lines. \label{fig::R}}
\end{figure}

The synthetic raw signals for the SHI and the THI for this density profile are plotted in Fig. \ref{fig::R}.
When one of the two signals reaches a maximum or a minimum, the trend of the plasma density can be inferred by observing the first derivative of the other DI. This let to safely unwrap the signal, making it more robust to fringe skips and fast density variation. 

\begin{figure}[htbp]
	\centering
	\includegraphics[width=.84\textwidth]{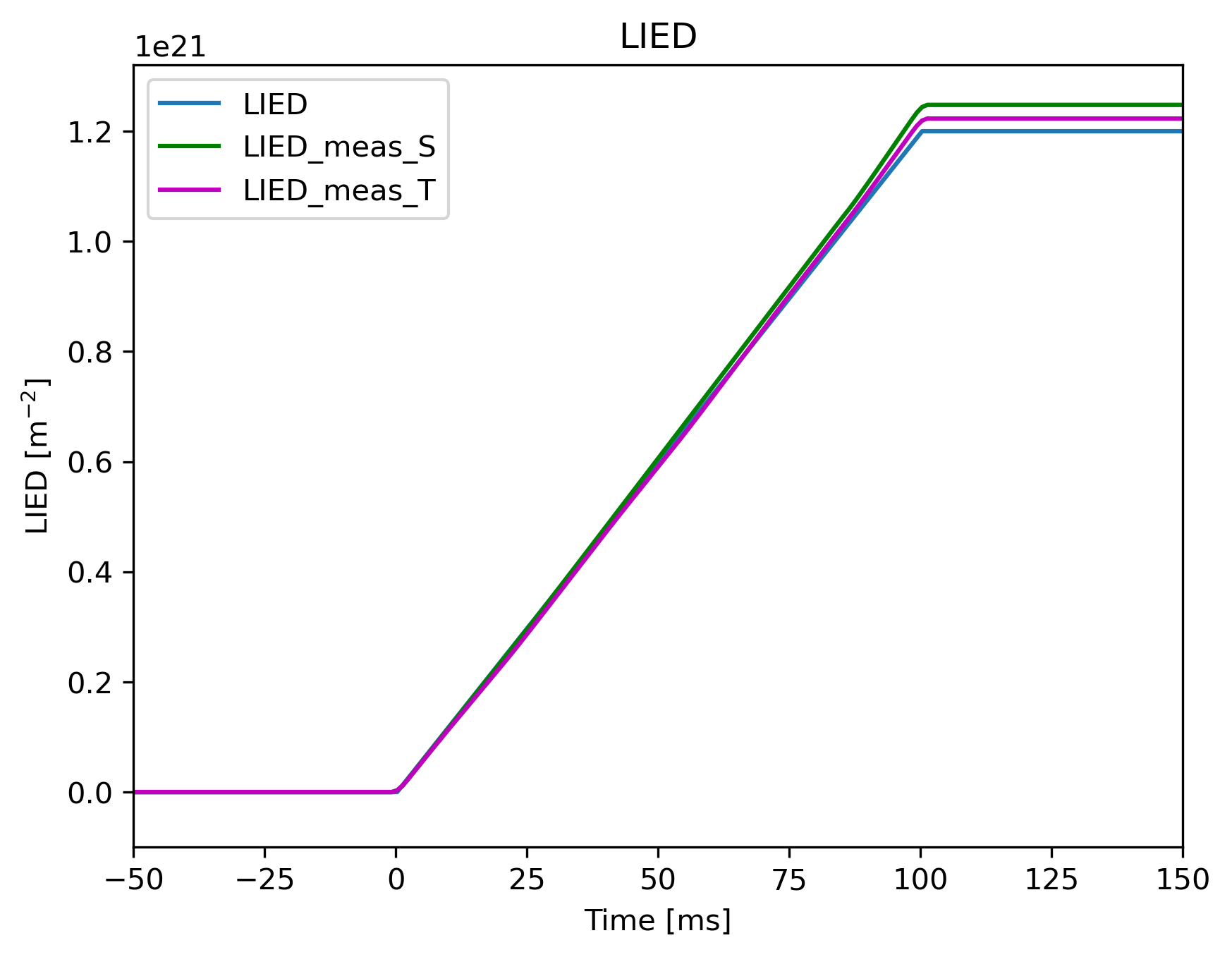}
	\caption{Synthetic Line Integrated Plasma Density and its reconstruction from the analysis of the SHI and THI signals for a plasma density ramp starting from $0$ to \SI{1.2E21}{\per \square \meter }. \label{fig::n_e}}
\end{figure}

The retrieved phase shifts of both the SHI and THI, after being unwrapped, are still affected by artifacts introduced by the inversion of the cosinusoidal function in eq. \ref{eq::R}. Indeed, when $\Delta_\phi$ is approaching the values $k \pi / 2 + \pi / 2$, with $k$ integer number, the error in retrieving the phase becomes more important and this particularly affects the THI, which is more sensitive and may underestimate the electron density due to the multiple peaks and troughs crossed during the measurement. Combining the two signals, it is possible to mitigate this effect. Due to the separation between the peaks and the trough of the SHI and THI, in the vicinity of those points it is possible to use the trend of the other DI measured signal, increasing the accuracy of the measurement. The reconstruction of the synthetic LIED obtained with this technique is plotted in Fig. \ref{fig::n_e}.

\section{Conclusion}
We studied a new possible implementation of combined second and third harmonic dispersion interferometers (cSTHI). This scheme maintain the same advantages of the DIs, wich are simple alignment procedure, stability and relative insensitivity to vibration, at the expense of a more expensive device and a more complicated setup. This setup allow to mitigate the problem of the fringe skips, since the comparison of the two interferometers propagating collinearly allows to reconstruct the LIED without ambiguity online, without the need of other diagnostics. This makes the combined SHI and THI suitable for larger machines, where fringe jumps and the fast density variation may limit the applicability of DIs. Moreover, the combination of the two signals allow to mitigate the artifacts introduced by the inversion of the cosinusoidal function present in eq. \ref{eq::R}, increasing the accuracy of the measured LIED.

At the present time, the main issues may be represented by the low conversion efficiency of the THGs, which may be overcome by using pulsed lasers or more sensitive detectors. In the next studies, we will investigate possible ways to improve the TH conversion efficiency. 

The schematic presented in this article may be adapted to other laser wavelengths and other applications of DI where high refractive index variation is expected.

\end{document}